\documentclass[prd,aps,a4paper,twocolumn,eqsecnum,nofootinbib,floatfix]{revtex4}

\newif\ifusesec
\usesectrue

\usepackage{graphicx}
\usepackage{amsmath,amsfonts,amssymb}
\usepackage[section]{placeins}
\usepackage{appendix}
\usepackage{mathtools}
\usepackage[caption=false,justification=justified]{subfig}
\usepackage{xcolor}
\definecolor{RED}{rgb}{1,0,0}
\usepackage{comment}
\usepackage{bm}
\usepackage{booktabs}
\usepackage{listings}
\newcommand{\beq}{\begin{equation}}
\newcommand{\eeq}{\end{equation}}
\newcommand{\bea}{\begin{eqnarray}}
\newcommand{\eea}{\end{eqnarray}}

\usepackage[normalem]{ulem}

\newcommand{\vs}{\varsigma}
\newcommand{\ethb}{\bar\eth}
\newcommand{\sY}[2]{{}_{#1}Y_{#2}}

\begin{document}
\title{Kerr–Newman perturbations unlocked: quasinormal modes, renormalized angular momentum and near-extremal spectra from Hintz's separation}
\author{Giorgio Di Russo$^{1}$, Donato Bini$^{2}$}
  \affiliation{
$^1$School of Fundamental Physics and Mathematical Sciences, Hangzhou Institute for Advanced Study, UCAS, Hangzhou 310024, China\\
$^2$Istituto per le Applicazioni del Calcolo ``M.~Picone'', CNR, I-00185 Rome, Italy\\
}
\date{\today}

\begin{abstract}
We study the coupled gravitational and electromagnetic perturbations of the Kerr–Newman spacetime, whose governing equations have recently been shown to be separable (see Ref. arXiv:2609.33661). The separability of the radial and angular equations opens up new possibilities for their analytical investigation. Both equations are characterized by three regular singularities, one of which is apparent, and an irregular singularity at infinity. This common singularity structure facilitates the computation of quasinormal modes through Leaver's continued-fraction method, which leads to four-term recurrence relations. Our results are in excellent agreement with the numerical findings of Ref. arXiv:2610.07142. In addition, (i) we compute the angular eigenvalue analytically up to third order in the rotation-frequency parameter $a\omega$, using Rayleigh--Schr\"odinger perturbation theory, (ii) we derive an analytical expression for the quasinormal-mode spectrum in the near-extremal regime, and (iii) we construct the radial solution within a post-Newtonian framework and derive a closed-form expression for the leading correction to the renormalized angular momentum, providing nontrivial consistency checks of the angular perturbative calculation.
\end{abstract}

\maketitle

\section{Introduction}

Black hole (BH) perturbation theory provides a powerful framework
for investigating the dynamics and stability of BH
spacetimes. Of particular interest is the spectrum of
quasinormal modes (QNMs), which characterizes the response
of a BH to external perturbations and governs the
ringdown phase of gravitational wave (GW) signals
\cite{Nollert:1999ji,Berti:2009kk}.
Since the QNM frequencies encode information about the
parameters of the underlying spacetime, their determination
plays a central role in BH spectroscopy and in
testing general relativity (GR) in the strong-field regime
\cite{LIGOScientific:2016lio,LIGOScientific:2021sio,LIGOScientific:2025wao}.

A recent example is provided by the observation of GW250114 \cite{LIGOScientific:2025rid}. The comparison of the observed signal with theoretical waveform templates indicates that the source is consistent with the coalescence of two slowly rotating BHs of nearly equal masses evolving along quasi-circular orbits. Moreover, the post-merger signal is consistent with the fundamental quadrupolar mode ($\ell=|m|=2$) of a Kerr BH and its first overtone, providing further observational support for the Kerr nature of astrophysical BHs.

From a mathematical perspective, BH perturbations, even in the simplest case of scalar fields, are often governed by differential equations of the Heun class \cite{Bianchi:2022wku}. A notable example is provided by the Teukolsky equation \cite{Teukolsky:1973ha}, whose radial and angular sectors can both be recast into the form of confluent Heun equations (CHEs), characterized by two regular singular points and an irregular singularity at infinity. In the radial sector, the two regular singularities correspond to the inner and outer horizons of the BH. One of the main technical difficulties stems from the lack of explicit analytical solutions and connection formulae in a generally tractable form. The determination of QNM frequencies amounts to solving these equations subject to appropriate boundary conditions, namely purely ingoing waves at the event horizon and purely outgoing waves at spatial infinity, together with regularity of the angular eigenfunctions.

Alongside direct numerical integration and WKB approximation techniques, a major breakthrough was achieved by Leaver \cite{Leaver:1985ax,Leaver:1990zz}, who developed a semi-analytical method based on continued fractions. This approach combines high numerical accuracy with computational efficiency and ease of implementation. The method was subsequently refined by Nollert \cite{Nollert:1993zz} (see also the review \cite{Nollert:1999ji}), allowing for a more efficient computation of highly damped QNMs.

A few years ago, a correspondence was established between the quantum Seiberg–Witten (qSW) curves of four-dimensional $\mathcal{N}=2$ supersymmetric gauge theories with gauge group $SU(2)$ \cite{Seiberg:1994rs,Seiberg:1994aj,Lerche:1996xu} in the Nekrasov–Shatashvili limit of the $\Omega$-background \cite{Nekrasov:2009rc} and the Heun equations governing black hole perturbations \cite{Aminov:2020yma}. This correspondence was subsequently extended to regular horizonless geometries, such as fuzzballs \cite{Bianchi:2022qph,DiRusso:2024hmd}, topological stars \cite{Bianchi:2023sfs,Heidmann:2023ojf,Bianchi:2025uis,Heidmann:2025pbb,Bianchi:2026lwm} and W-solitons \cite{Bianchi:2025ydq,Dima:2025tjz}.

A complementary description is provided by the Alday–Gaiotto–Tachikawa (AGT) correspondence \cite{Alday:2009aq}, which relates the partition functions of four-dimensional supersymmetric gauge theories to correlation functions in two-dimensional Liouville conformal field theory (CFT). In particular, the null-vector decoupling equations satisfied by five-point correlation functions involving a degenerate primary field reduce, in the semiclassical limit, to Heun equations. Within these frameworks, explicit analytical expressions for the connection formulae encoding the analytic continuation of local solutions between different singular points can be derived \cite{Consoli:2022eey,Bonelli:2022ten}. These connection formulae can be expressed in terms of the quantum periods associated with the two independent cycles of the underlying genus-one SW curve. Imposing the appropriate boundary conditions for QNMs then translates into quantization conditions involving these quantum periods.

Another important application of BH perturbation theory concerns the analytical computation of GW fluxes. In the extreme mass-ratio regime, the lighter companion of a binary system can be treated as a point-particle source perturbing the background spacetime generated by the heavier object. A systematic analytical approach to solving the perturbation equations was pioneered by Mano, Suzuki and Takasugi (MST) \cite{Mano:1996vt,Mano:1996mf}, who constructed solutions in terms of infinite series of hypergeometric and confluent hypergeometric functions. A key feature of these representations is that they are particularly suited to implementing a systematic post-Newtonian (PN) expansion, valid in the weak-field and slow-motion regime.

Within the MST formalism, the connection between the \lq\lq in" and \lq\lq up" solutions is established through the introduction of an auxiliary parameter known as the renormalized angular momentum (RAM). This quantity, which admits a mathematical interpretation as a Floquet exponent, is directly related to the quantum $a$-period of the SW curve through a simple relation \cite{Bianchi:2024vmi,Ivanov:2025ozg,Bini:2025ltr,Bini:2025bll,Bini:2026uqw}. The equivalence between the MST and qSW descriptions has been established, with the latter providing a natural framework for resumming logarithmic contributions to the gravitational-wave fluxes to all PN orders, thereby improving the convergence of the PN expansion \cite{Cipriani:2025ikx}. Originally developed for Kerr black hole perturbations \cite{Mano:1996vt} (see Ref.~\cite{Sasaki:2003xr} for a review), the MST formalism has recently been extended to a broader class of Heun-type differential equations \cite{Bini:2026foz,Bini:2026ftg,DiRusso:2026acn}.

The applicability of the aforementioned techniques relies crucially on the separability of the underlying perturbation equations into radial and angular sectors. In this respect, the long-standing and challenging problem of separating gravitational and electromagnetic perturbations of the Kerr--Newman (KN) spacetime (see, e.g., Refs. \cite{Chitre:1976bb, Chandrasekhar:1985kt}) was recently solved by P.~Hintz \cite{Hintz:2026jiw}. For more than fifty years the second-order equations had resisted separation into angular and radial parts, despite substantial progress obtained through slow-rotation expansions, which also established isospectrality~\cite{Pani:2013ija}, approximate treatments~\cite{Berti:2005eb}, fully numerical computations of the QNMs~\cite{Dias:2015wqa,Dias:2021yju}, and analyses of the near-extremal regime and of zero-damped modes~\cite{Mark:2014aja,Zimmerman:2015trm}.

 Hintz's idea was to work with first-order equations (in a Dirac-type form). In summary:

 \begin{enumerate}
\item The first-order equations are rewritten in a symmetric form built from the operators $\Delta^{1/2}\partial_r \mp i\partial_\theta$. The coupling between the two fields is then encoded in a single $2 \times 2$ matrix $A$.

\item An explicit $2\times2$ matrix integrating factor $X(r,\theta)$ is introduced to absorb the coupling matrix $A$. The key property of this transformation is that the resulting coefficient matrix splits exactly into the sum of a purely radial and a purely angular contribution, thereby enabling separation of variables.

\item The $\theta$ part is a self-adjoint eigenvalue problem with a complete set of eigenfunctions. What remains are two decoupled second-order radial equations. This step is exact for all complex frequencies.

\item Finally, mode stability is proven for real frequencies: the radial equation is transformed into an adjoint equation, a Fourier transform in $r$ is taken, and a modified Wronskian that stays constant is used. Its sign forces the leading coefficient at the horizon to vanish, which rules out outgoing modes with real frequency. The zero-frequency case is handled separately.
\end{enumerate}

The paper is organized as follows. In Sec.~II, we solve the angular eigenvalue problem perturbatively up to third order in $a\omega$. In Sec.~III, we recast the separated radial and angular equations into their canonical form and analyze their singularity structure. In Sec.~IV, we implement Leaver's continued-fraction method to compute the QNM spectrum. Section~V is devoted to the PN construction of the radial solution and the analytical determination of the RAM. In Sec.~VI, we derive an analytical expression for the QNM frequencies in the near-extremal regime. Finally, in Sec.~VII, we summarize our results and discuss future perspectives.

We use the KN metric with the signature $(+,-,-,-)$, customary in the Newman--Penrose (NP) formalism; see, e.g., Ref. \cite{Chandrasekhar:1985kt}.

\section{Hintz's angular problem}

We assume the time and azimuthal dependence $e^{-i\omega t+im\phi}$. Let $\vs=\pm 1$ denote the spin
label (positive/negative spin system, not a spin weight). The angular problem in the basis
of Destounis--Cardoso--Hintz (DCH) \cite{Destounis:2026ljd} reads
\begin{equation}\label{eq:DCH}
\begin{pmatrix}\Theta_1 & i(\partial_\theta+\Theta_0)\\ i(\partial_\theta-\Theta_0) & -\Theta_1\end{pmatrix}
\begin{pmatrix}\chi_1\\ \chi_2\end{pmatrix}=\lambda\begin{pmatrix}\chi_1\\ \chi_2\end{pmatrix},
\end{equation}
with
\begin{align}
\Theta_0&=\frac32\cot\theta+\vs\Big(\frac{m}{\sin\theta}-\gamma_1\,a\omega\sin\theta\Big),\\
\Theta_1&=-\kappa-\vs\,\gamma_2\,a\omega\cos\theta,
\end{align}
and the constants
\begin{equation}\label{eq:consts}
\kappa=\frac{3M}{2Q},\quad \gamma_1=\frac{M^2+Q^2}{M^2-Q^2}\,,\quad
\gamma_2=\frac{2MQ}{M^2-Q^2}\,,
\end{equation}
with $\kappa,\gamma_1,\gamma_2$ depending only on $M/Q$.

The PN weights, used in Secs.~\ref{sec:radial} and \ref{sec:PN}, are defined as
\begin{equation}\label{eq:rulePN}
M\to M\eta^2,\quad Q\to Q\eta^2,\quad a\to a\eta^2,\quad \omega\to\omega\eta\,.
\end{equation}
 The angular problem can be tackled in perturbation theory as in Ref. \cite{Berti:2005gp} by considering the small-$a\omega$ limit, $a\omega\ll 1$. In such an expansion the ansatz for the separation constant $\lambda$ can be written as
\beq\label{eq:series}
\lambda=\lambda_0+\lambda_1 a\omega+\lambda_2 a^2\omega^2+\lambda_3a^3\omega^3+O((a\omega)^4)\,.
\eeq

In Eq.~\eqref{eq:DCH} let us set $x=\cos\theta$, $\varrho\equiv\sqrt{1-x^2}$, $\partial_\theta=-\varrho\,\partial_x$, and let us introduce the rescaled functions
\begin{equation}
\chi_1=(1-x^2)^{1/4}\,\xi(x),\qquad \chi_2=(1-x^2)^{1/4}\,\chi(x),
\end{equation}
so that 
\beq
\int(|\chi_1|^2+|\chi_2|^2)d\theta=\int_{-1}^1(|\xi|^2+|\chi|^2)dx\,.
\eeq

Next, denoting   $\mu\equiv\vs m$, let us define the spin-raising and spin-lowering (ladder) operators acting on spin weight $s$:
\bea
\eth_s f&=&\varrho f'+\frac{\mu+sx}{\varrho}f,\nonumber\\ 
\ethb_s f&=&\varrho f'-\frac{\mu+sx}{\varrho}f .
\eea
Since $-\varrho\partial_x(\varrho^{1/2}f)=\varrho^{1/2}(-\varrho f'+\tfrac{x}{2\varrho}f)$,
the weight $\varrho^{1/2}$ combines with the $\tfrac32\cot\theta$ term into the spin-weight
terms $2x/\varrho$ (first row) and $x/\varrho$ (second row). 
Eq.~\eqref{eq:DCH} then becomes
\begin{equation}\label{eq:H}
\mathcal H\begin{pmatrix}\xi\\ \chi\end{pmatrix}=\lambda\begin{pmatrix}\xi\\ \chi\end{pmatrix},\qquad
\mathcal H=\mathcal H_0+\vs\,a\omega \,\mathcal V,
\end{equation}
with
\begin{align}
\mathcal H_0&=\begin{pmatrix}-\kappa & -i\,\ethb_2\\ -i\,\eth_1 & \kappa\end{pmatrix},\\
\mathcal V&=\begin{pmatrix}-\gamma_2\,x & -i\gamma_1\varrho\\ i\gamma_1\varrho & \gamma_2\,x\end{pmatrix}.
\end{align}
$\mathcal H$ is exactly linear in $a\omega$, and $\mathcal H_0$ and $\mathcal V$ are Hermitian with respect to the scalar product 
\beq
\langle u,v\rangle=\int_{-1}^1(\bar u_1v_1+\bar u_2v_2)dx,
\eeq
since $(\ethb_2)^\dagger=-\eth_1$.
Hence, for real $a\omega$, $\mathcal H$ is Hermitian and the 
perturbative coefficients $\lambda_k$ are real. The perturbative expansion is performed for real frequencies and subsequently analytically continued to complex frequencies when solving the QNM eigenvalue problem. The spin label $\vs$ enters only through $\mu=\vs m$ and the factor $\vs a\omega$.

\subsection{Perturbation theory}
At $a=0$ the angular problem is solved exactly in terms of the spin-weighted spherical
harmonics $\sY sL$ with azimuthal number $\mu$, normalized on $x\in [-1,1]$:
\begin{equation}
\sY sL\propto(1-x)^{\frac{|\mu+s|}{2}}(1+x)^{\frac{|\mu-s|}{2}}
P^{(|\mu+s|,|\mu-s|)}_{L-\max(|\mu|,|s|)}(x).
\end{equation}
They satisfy
\begin{equation}
\ethb_2 (\sY2L)=-\sigma_L\, \sY1L,\qquad \eth_1(\sY1L)=\sigma_L\,\sY2L,\label{eq:eth}
\end{equation}
with 
\beq
\sigma_L=\sqrt{\Lambda_L}\,,\qquad \Lambda_L=(L-1)(L+2).
\eeq
Here the relative phases are fixed by defining $\sY2L\equiv\sigma_L^{-1}\eth_1\,\sY1L$ and by choosing the phases of $\sY1L$ such that $\langle1,L+1|x|1,L\rangle>0$; with this convention Eqs.~(\ref{eq:eth}) and (\ref{eq:matel}) below hold exactly.
Hence $\mathcal H_0$ closes on
each two-dimensional subspace $\{\sY1L,\sY2L\}$, and its eigenvectors are
\begin{equation}\label{eq:eig0}
|L,b\rangle=\begin{pmatrix}p_{Lb}\,\sY1L\\ -i\,b\,q_{Lb}\,\sY2L\end{pmatrix},\qquad
\mathcal H_0|L,b\rangle=b\,R_L\,|L,b\rangle,
\end{equation}
with
\bea
R_L&=&\sqrt{\kappa^2+\Lambda_L},\nonumber\\
p_{Lb}&=&\sqrt{\tfrac{R_L-b\kappa}{2R_L}},\nonumber\\
q_{Lb}&=&\sqrt{\tfrac{R_L+b\kappa}{2R_L}}.
\eea

The sign $b=\pm1$ labels the
two branches: $b=+1$ is the gravitational-led branch and $b=-1$ the electromagnetic-led
branch. For the state $(\ell,b)$ the unperturbed eigenvalue is
\begin{equation}
\lambda_0=b\,R_\ell=b\sqrt{\kappa^2+(\ell-1)(\ell+2)}\,,
\end{equation}
valid for  $\ell\ge2 \ (b=+1)$ and $\ell\ge1\ (b=-1)$.

In perturbation theory the state $(\ell,b)$ couples to intermediate states $(L,b')$ with
$L=\ell,\ell\pm1$ and an independent sign $b'=\pm1$; we keep the prime to distinguish them
from the reference state.

Let $\mathcal P$ be the parity operator acting as $\mathcal P|L,b'\rangle=(-1)^L|L,b'\rangle$ on the whole unperturbed
basis, i.e.\ for every allowed $L\ge\max(|m|,1)$. One has
\begin{equation}
\mathcal H_0(-\mu)=\mathcal P\,\mathcal H_0(\mu)\,\mathcal P,\qquad \mathcal V(-\mu)=-\mathcal P\,\mathcal V(\mu)\,\mathcal P .
\end{equation}
Since $\mathcal V$ is built from $x$ and $\varrho$, each matrix element connects $L$ only to
$L$ or $L\pm1$. Its elements diagonal in $L$ are (see Eq.~\eqref{eq:matel} below) odd in $\mu$, and those with
$L\to L\pm1$ are even. 

These relations are exact and involve no truncation of the basis, so
they hold at every order of perturbation theory, even though at order $k$ the states
$L=\ell,\ell\pm1,\dots,\ell\pm k$ are reached in the eigenvector, while the eigenvalue at order $k$ involves only $|L-\ell|\le\lfloor k/2\rfloor$ (for $\lambda_{1,2,3}$ only $L=\ell,\ell\pm1$
contribute). It follows that $\mathcal H_0+c\,\mathcal V$ at $-\mu$ is unitarily equivalent to
$\mathcal H_0-c\,\mathcal V$ at $\mu$, so that $\lambda(c,-\mu)=\lambda(-c,\mu)$, i.e.\
\beq
\lambda_k(-m)=(-1)^k\lambda_k(m),
\eeq
and therefore
\begin{equation}\label{eq:isospec}
\lambda_k^{(\vs)}(m)=\vs^k\lambda_k(\vs m)=\lambda_k(m).
\end{equation}
Since the unitary equivalence holds for the full operator, the angular eigenvalue is in fact exactly $\vs$-independent, $\lambda^{(\vs=-1)}(a\omega,m)=\lambda^{(\vs=+1)}(a\omega,m)$, i.e., angular isospectrality holds exactly and, in particular, at every order. The coefficients $\lambda_1$ and $\lambda_3$ are odd in $m$ and $\lambda_2$ is even.

Perturbation theory requires the matrix elements of $\mathcal V$ between the unperturbed
eigenvectors $|L,b_1\rangle$ of Eq.~\eqref{eq:eig0}. Since each component of $|L,b_1\rangle$ is a
single spin-weighted harmonic, these reduce to matrix elements of the two functions $x$ and
$\varrho$ entering $\mathcal V$ between harmonics. We write $|s,L\rangle\equiv\sY sL$ and set
$\vs=1$ (so $\mu=m$).

Defining
\begin{equation}
F_L=\frac{\sqrt{(L+1)^2-m^2}}{(L+1)\sqrt{(2L+1)(2L+3)}},
\end{equation}
the only non-vanishing elements are
\bea
\langle s,L|x|s,L\rangle&=&-\frac{ms}{L(L+1)},\nonumber\\
\langle s,L+1|x|s,L\rangle&=&F_L\sqrt{(L+1)^2-s^2},\nonumber\\
\langle 1,L|\varrho|2,L\rangle&=&\frac{m\sigma_L}{L(L+1)},\nonumber\\
\langle 1,L+1|\varrho|2,L\rangle&=&-F_L\sqrt{(L-1)L},\nonumber\\
\langle 2,L+1|\varrho|1,L\rangle&=&F_L\sqrt{(L+2)(L+3)},\label{eq:matel}
\eea
together with those obtained by transposition (the functions are real). Since $x$ and $\varrho$ change $L$ by at most one unit, $\mathcal V$
connects $|L,b_1\rangle$ only to states with $L$ or $L\pm1$.

\paragraph*{Elements between eigenvectors.}
Inserting $|L,b_1\rangle=(p\,\sY1L,\,-ib_1q\,\sY2L)$ into
$\langle L_2,b_2|\mathcal V|L_1,b_1\rangle$, the diagonal entries of $\mathcal V$ ($\mp\gamma_2x$)
connect equal spin weights, and the off-diagonal ones ($\mp i\gamma_1\varrho$) connect $s=1$
with $s=2$; the factors $-ib_1$ make every element real. This gives three types of matrix elements, plus edge cases.

\begin{enumerate}
\item \emph{Diagonal}, $\langle L,b_1|\mathcal V|L,b_1\rangle$: using $p^2-2q^2=-(R_L+3b_1\kappa)/(2R_L)$
and $pq=\sigma_L/(2R_L)$,
\begin{equation}\label{eq:Vd}
D_{Lb_1}=-\frac{m}{L(L+1)}\Big[\frac{\gamma_1\Lambda_L}{b_1R_L}
+\frac{\gamma_2(b_1R_L+3\kappa)}{2b_1R_L}\Big].
\end{equation}

\item \emph{Same $L$, opposite branch}, $\langle L,-b_1|\mathcal V|L,b_1\rangle$:
\begin{equation}\label{eq:Vx}
X_L=\frac{m\sigma_L}{L(L+1)R_L}\Big(\tfrac32\gamma_2-\kappa\gamma_1\Big),
\end{equation}
with the phase conventions of Eqs.~\eqref{eq:eig0} and \eqref{eq:matel}. Since $\lambda_3$ contains only closed-loop products $V_{0n}V_{nk}V_{k0}$, it is invariant under rephasings of the basis; what matters is that all elements are computed in one consistent convention.

\item \emph{From $L$ to $L+1$}, $\langle L+1,b_2|\mathcal V|L,b_1\rangle$, with
$p\equiv p_{Lb_1}$, $q\equiv q_{Lb_1}$, $p'\equiv p_{L+1,b_2}$, $q'\equiv q_{L+1,b_2}$:
\bea\label{eq:Vup}
U_L(b_1\!\to\!b_2)&=& F_L\Big[-\gamma_2\,p'p\sqrt{L(L+2)}
\nonumber\\
&+&\gamma_2\,b_1b_2\,q'q\sqrt{(L-1)(L+3)}\nonumber\\
&+&\gamma_1\,b_1\,p'q\sqrt{(L-1)L}
\nonumber\\
&-&\gamma_1\,b_2\,q'p\sqrt{(L+2)(L+3)}\Big].
\eea
The element from $L$ to $L-1$ is $U_{L-1}(b_2\!\to\!b_1)$, by hermiticity.

\item \emph{Edge cases.}
$F_L$ vanishes for $L+1=|m|$, so there is no transition to a state with $L<|m|$. For $L=1$ the
formal state $(1,+1)$ drops out automatically ($p_{1,+1}=0$ and $\sqrt{L-1}=0$). When the
reference state is the electromagnetic dipole ($\ell=1$, $b=-1$), the states with $L=\ell-1=0$
do not exist and must be removed from the sums by hand.

\end{enumerate}

Let us denote $0\equiv(\ell,b)$, $E_n=b_nR_{L_n}$, $\Delta E_n=\lambda_0-E_n$, and let
$S=\{(\ell,-b),(\ell\pm1,\pm1)\}$ be the intermediate states. Then
\bea
\lambda_1&=&-\frac{m}{\ell(\ell+1)}\left[\frac{\gamma_1(\ell-1)(\ell+2)}{\lambda_0}
+\frac{\gamma_2(\lambda_0+3\kappa)}{2\lambda_0}\right],\nonumber\\
\lambda_2&=&\frac{X_\ell^2}{2\lambda_0}
+\sum_{b'=\pm1}\Big[\frac{U_\ell(b\!\to\!b')^2}{bR_\ell-b'R_{\ell+1}} 
+\frac{U_{\ell-1}(b'\!\to\! b)^2}{bR_\ell-b'R_{\ell-1}}\Big],\nonumber\\
\label{eq:l3}
\lambda_3&=&\sum_{n,k\in S}\frac{V_{0n}V_{nk}V_{k0}}{\Delta E_n\Delta E_k}
-\lambda_1\sum_{n\in S}\frac{V_{0n}^2}{\Delta E_n^2}.
\eea
In $\lambda_3$ the elements $V_{nk}$ between intermediate states are $D$ on the diagonal,
$X_{\ell\pm1}$ between the branches at $\ell\pm1$, and $U$ between $\ell\pm1$ and
$(\ell,-b)$; they vanish between $\ell-1$ and $\ell+1$. For the dipole start
($\ell=1$, $b=-1$) take $S=\{(2,\pm1)\}$.

For $Q\to0$, DCH write $\lambda=b(\kappa+\tfrac{Q}{M}\tilde\lambda)$. In this limit, the Teukolsky separation constant, defined as $\Lambda_s={}_s A_{\ell m}(a\omega)+(a\omega)^2-2ma\omega$, with ${}_s A_{\ell m}(0)=\ell(\ell+1)-s(s+1)$, is related to $\tilde\lambda$ through
\begin{equation}
\Lambda_s=3\tilde\lambda+2-s(s+1),
\end{equation}
where $s=2$ for $b=+1$ and $s=1$ for $b=-1$.
Eq.~\eqref{eq:l3} gives
\begin{equation}
3\tilde\lambda_1\to-2m-\frac{2ms^2}{\ell(\ell+1)},
\end{equation}
which is the first-order Teukolsky coefficient. All $\lambda_k=O(Q/M)$ as $Q\to0$. Note, however, that the coefficients scale as $\gamma_{1,2}\propto(M^2-Q^2)^{-1}$, so that the effective expansion parameter is $\gamma_{1,2}\,a\omega$ (compared with the level spacing) rather than $a\omega$; the expansion therefore degrades as $Q\to M$ and, at fixed small $a$, near extremality (see Sec.~\ref{sec:NE}).

Explicit expressions of the corrections $\lambda_i$, $i=1,2,3$ are given in the ancillary file accompanying this paper.

\section{Separated equations in canonical form}\label{sec:radial}

Both separated equations are brought to normal form, $y''+\mathcal Q\,y=0$, by removing the
first-derivative term. In this form their singular structure is manifest and is the same in the
two cases: two regular singular points, one irregular singular point at infinity, and one
apparent singularity. This is the starting point of the Leaver construction discussed in 
Sec.~\ref{sec:leaver}.

\subsection{Radial equation}
Recalling the notation $\Delta=r^2-2Mr+a^2+Q^2=(r-r_+)(r-r_-)$ and $\mu_Q\equiv M^2-Q^2$, Hintz's radial equation
for $W(r)$ reads
\begin{equation}\label{eq:radial}
W''+\mathcal F(r)\,W'+\mathcal G(r)\,W=0,
\end{equation}
with
\begin{align}
\Delta\,\mathcal G&=\kappa^2{-}\lambda^2{+}\frac{6i\vs\omega M(Mr{-}Q^2)}{\mu_Q}
{-}\frac{4\omega^2Q^2(Mr{-}Q^2)^2}{\mu_Q^2},\nonumber\\
\Delta\,\mathcal F&=(1-3\vs)(r-M)+2i\big[am-(r^2+a^2)\omega\big]\nonumber\\
&-\frac{4i\omega Q^2\Delta}{\mu_Q}-\frac{4i\omega MQ^2\Delta}{\mathcal D(r)},
\end{align}
and
\begin{align}
    \mathcal D(r)&=\mu_Q(3\vs M+2Q\lambda)+4i\omega Q^2(Mr-Q^2)\nonumber\\
&\equiv4i\omega MQ^2\,(r-r_s)\,,\nonumber\\
r_s&=\frac{Q^2}{M}+\frac{i\mu_Q(3\vs M+2Q\lambda)}{4\omega MQ^2}.
\end{align}

The corresponding normal form is achieved with $W=e^{-\frac12\int\mathcal F}\,\psi$,
\begin{equation}\label{eq:QR}
\psi''+\mathcal Q_R(r)\,\psi=0,\qquad \mathcal Q_R=\mathcal G-\tfrac14\mathcal F^2-\tfrac12\mathcal F',
\end{equation}
or, equivalently,
\begin{equation}\label{eq:QRpf}
\mathcal Q_R=\omega^2+\sum_{j=\pm,s}\Big[\frac{A_j}{(r-r_j)^2}+\frac{B_j}{r-r_j}\Big].
\end{equation}
The double-pole coefficients follow from the residues $f_j$ of $\mathcal F$ at $r_j$, as
$A_j=\tfrac12f_j-\tfrac14f_j^2$:
\bea
f_\pm&=&\frac{1-3\vs}{2}\mp2i\varpi_\pm,\qquad
\varpi_\pm\equiv\frac{(r_\pm^2+a^2)\,\omega-am}{r_+-r_-}\,,\nonumber\\
f_s&=& -1,
\eea
so that
\begin{equation}
A_\pm=\tfrac14\Big[1-\big(\tfrac{1+3\vs}{2}\pm2i\varpi_\pm\big)^2\Big],\qquad A_s=-\tfrac34 .
\end{equation}
The simple-pole residues $B_\pm$, $B_s$ are lengthy and are given in the ancillary file; they obey the sum rule
\begin{equation}\label{eq:sumR}
B_++B_-+B_s=\omega\,\big(3i\vs+4M\omega\big),
\end{equation}
which is the $1/r$ coefficient of $\mathcal Q_R$ at infinity.

The local behaviours are as follows:

\begin{itemize}

\item $r\to r_\pm$: $\psi\sim(r-r_\pm)^{f_\pm/2}$ or $(r-r_\pm)^{1-f_\pm/2}$, i.e.,
$W\sim1$ or $(r-r_\pm)^{1-f_\pm}$. The ingoing solution at the future horizon is the one with
$W$ regular, $\psi\sim(r-r_+)^{f_+/2}$. This follows from the term $-2iK/\Delta$ in $\mathcal F$, with $K=(r^2+a^2)\omega-am$: it corresponds to $W\propto e^{i\int K\,dr/\Delta}\,u$, so that an ingoing $u\sim e^{-i\int K\,dr/\Delta}$ gives a regular $W$.

\item $r\to r_s$: exponents $-\tfrac12$, $\tfrac32$, i.e.\ $W\sim(r-r_s)^0,(r-r_s)^2$. No logarithmic term arises, so that the
monodromy is trivial: $r_s$ is an apparent singularity.

\item $r\to\infty$: irregular singular point, $\psi\sim e^{\pm i\omega r}r^{\pm\rho_\infty}$
with $\rho_\infty=-\tfrac32\vs+2iM\omega$ for the outgoing branch $e^{+i\omega r}$.

\end{itemize}

Under the PN scaling~\eqref{eq:rulePN}, $\omega r_s=O(1)$, so $r_s$ lies in the far zone. The only
exception is the EM dipole with $\vs=+1$, where $3\vs M+2Q\lambda_0=0$; there one uses
$\vs=-1$, which is allowed by isospectrality.

\subsection{Angular equation}
Let us denote $x=\cos\theta$ and $w(x)=\tfrac32x+\vs m$. In Eq.~\eqref{eq:DCH},
$\Theta_0=[w-\vs\gamma_1a\omega\,(1-x^2)]/\sin\theta$ and $\Theta_1=-\kappa-\vs\gamma_2a\omega\,x$.
With $\chi_1=\phi_1$, $\chi_2=\sqrt{1-x^2}\,\phi_2$, the Dirac system becomes
\begin{align}
0&=(\Theta_1-\lambda)\,\phi_1+i\Big[-(1-x^2)\phi_2'\nonumber\\
&\quad+\big(x+w-\vs\gamma_1a\omega\,(1-x^2)\big)\phi_2\Big],
\label{eq:ang1}\\
0&=-i\Big[(1-x^2)\phi_1'+\big(w-\vs\gamma_1a\omega\,(1-x^2)\big)\phi_1\Big]\nonumber\\
&\quad-(\Theta_1+\lambda)(1-x^2)\,\phi_2.
\label{eq:ang2}
\end{align}
Eliminating $\phi_1$ gives
\beq
\label{eq:angphi2}
\phi_2''+p(x)\,\phi_2'+q(x)\,\phi_2=0\,,
\eeq
where
\bea
p(x)&=&\frac{3x}{x^2-1}-\frac{4\vs a\omega\,MQ^2}{\mathcal D_A(x)}\,,\nonumber\\
\mathcal D_A(x)&=&\mu_Q(3M+2Q\lambda)+4\vs a\omega\,MQ^2x\nonumber\\
&\equiv & 4\vs a\omega\,MQ^2\,(x-x_s)\,,\nonumber\\
x_s&=& -\frac{\mu_Q(3M+2Q\lambda)}{4\vs a\omega\,MQ^2}.
\eea
$\mathcal D_A$ enters $p$ exactly as $\mathcal D$ enters $\mathcal F$. The coefficient $q(x)$ is lengthy and is given in the ancillary file. 

The corresponding normal form is obtained through $\phi_2=e^{-\frac12\int p}\,\psi=(1-x^2)^{-3/4}\,\mathcal D_A(x)^{1/2}\,\psi$,
\begin{equation}\label{eq:QA}
\psi''+\mathcal Q_A(x)\,\psi=0,
\end{equation}
\begin{equation}\label{eq:QApf}
\mathcal Q_A=-a^2\omega^2+\sum_{j=\pm,s}\Big[\frac{\mathcal A_j}{(x-x_j)^2}+\frac{\mathcal B_j}{x-x_j}\Big],
\qquad x_\pm=\pm1,
\end{equation}
with
\begin{equation}
\mathcal A_\pm=-\frac{(\vs m\pm2)^2-1}{4},\qquad \mathcal A_s=-\tfrac34,
\end{equation}
and simple-pole residues (see the ancillary file) obeying
\begin{equation}
\label{eq:sumA}
\mathcal B_++\mathcal B_-+\mathcal B_s=3\vs a\omega .
\end{equation}

The local behaviours are given by
\begin{itemize}
\item $x\to\pm1$: $\psi\sim(1\mp x)^{\frac12\pm'\frac12|\vs m\pm2|}$; the regular solution
takes $+\tfrac12|\vs m\pm2|$ (for $|\vs m\pm2|=0$ the two exponents coincide and the second solution is logarithmic).
\item $x\to x_s$: exponents $-\tfrac12$, $\tfrac32$, i.e.\ $\phi_2\sim(x-x_s)^0,(x-x_s)^2$:
apparent singularity. For small $a\omega$, $|x_s|\gg1$, except for the EM dipole ($\ell=1$, $b=-1$), where $3M+2Q\lambda_0=0$ and $x_s=-\mu_Q\lambda_1/(2\vs MQ)+O(a\omega)=-m/(2\vs)+O(a\omega)$, since $\lambda_1=m\gamma_2/2$ for $(\ell,b)=(1,-1)$. Thus $x_s=\mp\frac12$ for $m=\pm1$, inside the physical interval, and $x_s=O(a\omega)\to0$ for $m=0$. Unlike the radial case, switching to $\vs=-1$ does not help, since $\mathcal D_A$ contains $3M$ rather than $3\vs M$. The electromagnetic dipole is therefore excluded from the present
implementation of Leaver's method. It may be treated separately by eliminating $\phi_2$ instead of $\phi_1$, which leads to a different apparent singularity located outside the physical interval for sufficiently small $a\omega$. 
\item $x\to\infty$: irregular singular point, $\psi\sim e^{\pm a\omega x}x^{\mp\frac32\vs}$.
\end{itemize}

\section{Leaver continued fractions}\label{sec:leaver}

We can now solve the two normal-form equations of Sec.~\ref{sec:radial} by using  Leaver's method. The
eigenvalue problem is two-dimensional: $\omega$ and $\lambda$ are fixed together by requiring
the radial and the angular continued fractions to vanish simultaneously.

\subsection{Radial equation}

By using the compact variable
\begin{equation}
z=\frac{r-r_+}{r-r_-}\in[0,1),
\end{equation}
which maps the horizon to $z=0$ and spatial infinity to $z=1$, we write
\begin{equation}\label{eq:ansR}
\psi=\sqrt{\Delta}\;e^{i\omega r}\,(r-r_+)^{-\rho_+/2}\,(r-r_-)^{\rho_1}\,(r-r_s)^{\rho_s}
\sum_{n\ge0}a_n\,z^n .
\end{equation}

The three exponents are fixed so that the recurrence for $a_n$ has the smallest possible number of terms, 
and so that the boundary conditions are built in:
\begin{itemize}
\item $\rho_s$: the coefficient of the double pole at $r=r_s$ must vanish,
$\rho_s(\rho_s-1)+A_s=0$. With $A_s=-\tfrac34$ this gives $\rho_s=-\tfrac12$ (since $r_s$ is apparent, every local solution is $(r-r_s)^{-1/2}$ times a function holomorphic at $r_s$, so that this choice leaves a series holomorphic there; the other root, $\tfrac32$, would leave a double pole and is not equivalent).
\item $\rho_+$: the double pole at $r=r_+$ must vanish, $\rho_+^2=1-4A_+$. The ingoing branch
($W$ regular at the future horizon) is
\begin{equation}
\rho_+=1-f_+=\frac{1+3\vs}{2}+2i\varpi_+ .
\end{equation}
\item $\rho_1$: the leading term at $z\to1$ ($r\to\infty$) must vanish. Using the sum
rule~\eqref{eq:sumR},
\begin{align}
\rho_1&=\frac{\rho_+-1}{2}+\frac{i(B_++B_-+B_s)}{2\omega}\nonumber\\
&=\frac{\rho_+-1}{2}-\frac32\vs+2iM\omega ,
\end{align}
which together with $e^{i\omega r}$ gives the outgoing behaviour
$\psi\sim e^{i\omega r}r^{\rho_\infty}$ at infinity.
\end{itemize}

Inserting Eq.~\eqref{eq:ansR} gives a four-term recurrence,
\beq\label{eq:recR}
\alpha^{\rm R}_n a_{n+1}+\beta^{\rm R}_n a_n+\gamma^{\rm R}_n a_{n-1}+\delta^{\rm R}_n a_{n-2}=0\,, 
\eeq
with
\beq
a_{-1}=a_{-2}=0,
\eeq
and where the fourth term is produced by the apparent singularity. We eliminate $B_+$ with the sum
rule~\eqref{eq:sumR}. The coefficients of the recursion are given by
\begin{widetext}
\bea
\alpha^{\rm R}_n&=& 4(n+1)(r_+-r_s)(n+1-\rho_+)\,\omega^2,\nonumber\\
\beta^{\rm R}_n&=& 2\omega\Big\{-2n^2(r_-+2r_+-3r_s)\,\omega
+2n\omega\big[r_--2r_++r_s+(r_-+2r_+-3r_s)\rho_+-3\vs(r_+-r_s)\nonumber\\
&{+}& 2i(2M{-}r_-{+}r_+)(r_+{-}r_s)\,\omega\big]{-}i\Big[B_-(r_+{-}r_s)(\rho_+{-}1)
{+}(\rho_+{-}1)\big(B_s(r_+{-}r_s){-}i\omega\,(r_-{+}r_+(\rho_+{-}1){-}r_s\rho_+)\nonumber\\
&+& 2(r_+-r_-)(r_+-r_s)\,\omega^2\big)+(r_+-r_s)\big(1-\rho_++2i(r_--r_+)\omega\big)\big(B_-+B_s-\omega(3i\vs+4M\omega)\big)\Big]\Big\},
\nonumber\\
\gamma^{\rm R}_n&=&\omega^2\Big\{r_+\big[4A_--4(1+B_-r_s)+(\rho_+-2n-3\vs)^2
-4i\big(2r_s+(2M-r_s)(2n-\rho_++3\vs)\big)\omega+16M(r_s-M)\,\omega^2\big]\nonumber\\
&{-}& 4r_-^2\big[B_-{-}i\omega\,(2n{-}2{-}\rho_+{+}3\vs{-}4iM\omega)\big]
{+}r_s\big[{-}4A_-{-}(6n{-}2{-}3\rho_+{+}3\vs{-}4iM\omega)(2n{-}2{-}\rho_+{+}3\vs{-}4iM\omega)\big]\nonumber\\
&{+}& 2r_-\big[4n^2{+}2B_-(r_+{+}r_s){+}(2{+}\rho_+{-}3\vs{+}4iM\omega)\big(2{+}\rho_+{+}2i(r_+{+}r_s)\omega\big)
{+}2n\big({-}4{-}2\rho_+{+}3\vs{-}2i(2M{+}r_+{+}r_s)\omega\big)\big]\Big\},\nonumber\\
\delta^{\rm R}_n&=&-(r_--r_s)\,\omega^2\Big[4A_-+(2n-4-\rho_++3\vs-4iM\omega)(2n-2-\rho_++3\vs-4iM\omega)\Big].
\eea
\end{widetext}
Because $r_s$ is apparent and the factor $(r-r_s)^{-1/2}$ has been extracted, $\sum_na_nz^n$ is holomorphic at the image of the apparent singularity, $z_s=(r_s-r_+)/(r_s-r_-)$, and its radius of convergence is not limited by $z_s$. For large $n$ the characteristic roots of Eq.~\eqref{eq:recR} are $t=1$ (double, from the irregular point at infinity) and $t=1/z_s$. The condition $|z_s|>1$ thus concerns the asymptotic structure of the four-term recurrence, and hence the minimal-solution argument after the elimination of Sec.~\ref{sec:gauss}, rather than the convergence of the series. For all the QNMs reported in Tables~\ref{tab:leaver} 
and \ref{tab:multipoles}, we find
$1.023\lesssim |z_s|\lesssim 1.247$ and
$36.3\lesssim |x_s-1|\lesssim 100.1$ for $\vs=+1$.
Both conditions are also satisfied for $\vs=-1$.
In the near-extremal regime, investigated in
Sec.~\ref{sec:NE}, we find
$1.002\lesssim |z_s|\lesssim 1.039$ and
$2.27\lesssim |x_s-1|\lesssim 2.48$ for $\vs=+1$,
whereas the condition $|x_s-1|>2$ is no longer satisfied
for $\vs=-1$.
Thus, the choice $\vs=+1$ ensures that both conditions
are fulfilled for all the QNMs considered in this work.

\subsection{Angular equation}

Expanding around $x=1$,
\begin{align}\label{eq:ansA}
\psi&=e^{\vs a\omega x}\,(1-x)^{\frac12+\frac12|\vs m+2|}\,(x+1)^{\frac12+\frac12|\vs m-2|}\,
(x-x_s)^{-\frac12}\nonumber\\
&\times\sum_{n\ge0}c_n\,(x-1)^n .
\end{align}

The exponents at $x=\pm1$ are the regular ones of Sec.~\ref{sec:radial}. The exponent at $x_s$
is fixed by requiring the double pole there to vanish, which gives $-\tfrac12$ or
$\tfrac32$; we take $-\tfrac12$. The factor $e^{\vs a\omega x}$ follows from
$\mathcal Q_A\to-a^2\omega^2$ at infinity.

We again obtain a four-term recurrence,
\begin{equation}\label{eq:recA}
\alpha^{\rm A}_n c_{n+1}+\beta^{\rm A}_n c_n+\gamma^{\rm A}_n c_{n-1}+\delta^{\rm A}_n c_{n-2}=0,
\end{equation}
and eliminate $\mathcal B_+$ with the sum rule~\eqref{eq:sumA}. Writing
$k_\pm\equiv|\vs m\pm2|$, the coefficients are
\begin{widetext}
\bea
\alpha^{\rm A}_n&=&-4(n+1)(x_s-1)\,(n+1+k_+),\nonumber\\
\beta^{\rm A}_n&=& 6n^2-2n-1-x_s(2n^2+2n+1)-4\mathcal B_s(1-x_s)+4\mathcal B_-(x_s-1)
-8\vs a\omega\,(n+2)(x_s-1)\nonumber\\
&-&\big[1+2n(x_s-3)+x_s+4\vs a\omega\,(x_s-1)\big]k_+
-(x_s-1)\,k_-\,(1+2n+k_+),\nonumber\\
\gamma^{\rm A}_n&=& 2n^2-4n+1-4\mathcal B_-+2\mathcal B_s(x_s-1)
+2\vs a\omega\,\big(5-2n(x_s-3)-3x_s\big)\nonumber\\
&+& 2\big(n-1-\vs a\omega\,(x_s-3)\big)k_+
+k_-\big(2n-2-2\vs a\omega\,(x_s-1)+k_+\big),\nonumber\\
\delta^{\rm A}_n&=& 2\vs a\omega\,\big(2n+k_++k_-\big).
\eea
\end{widetext}
As in the radial case, the series is holomorphic at the apparent singularity $x_s$. The condition $|x_s-1|>2$, which holds for small $a\omega$ except for the EM dipole (Sec.~\ref{sec:radial}), concerns the asymptotic structure of the recurrence rather than the convergence of the series at $x=-1$.

\subsection{Reduction to three-term recurrences}\label{sec:gauss}
A four-term recurrence $\alpha_na_{n+1}+\beta_na_n+\gamma_na_{n-1}+\delta_na_{n-2}=0$ is
reduced to a three-term one by Gaussian elimination~\cite{Leaver:1985ax,Leaver:1990zz}. Set
$\hat\alpha_n=\alpha_n$, $\hat\beta_n=\beta_n$, $\hat\gamma_n=\gamma_n$ for $n=0,1$, and for
$n\ge2$
\begin{align}\label{eq:gauss}
\hat\alpha_n=\alpha_n,\qquad
\hat\beta_n=\beta_n-\frac{\delta_n}{\hat\gamma_{n-1}}\,\hat\alpha_{n-1}\,,\nonumber\\
\hat\gamma_n=\gamma_n-\frac{\delta_n}{\hat\gamma_{n-1}}\,\hat\beta_{n-1},\qquad
\hat\delta_n=0 .
\end{align}
The same reduction is applied to Eqs.~\eqref{eq:recR} and~\eqref{eq:recA}, giving
$\hat\alpha_na_{n+1}+\hat\beta_na_n+\hat\gamma_na_{n-1}=0$.

\subsection{Continued fractions and quantization}
The three-term recurrence admits a minimal solution compatible with $a_{-1}=0$ if and only if
\begin{equation}\label{eq:CF}
0=\hat\beta_0-\cfrac{\hat\alpha_0\hat\gamma_1}{\hat\beta_1-\cfrac{\hat\alpha_1\hat\gamma_2}
{\hat\beta_2-\cfrac{\hat\alpha_2\hat\gamma_3}{\hat\beta_3-\dots}}} .
\end{equation}
For computing overtones it is numerically convenient to use the $k$-th inversion,
\begin{equation}\label{eq:CFk}
0=\hat\beta_k-\cfrac{\hat\alpha_{k-1}\hat\gamma_k}{\hat\beta_{k-1}-\cfrac{\hat\alpha_{k-2}\hat\gamma_{k-1}}
{\hat\beta_{k-2}-\dots-\cfrac{\hat\alpha_0\hat\gamma_1}{\hat\beta_0}}}
-\cfrac{\hat\alpha_k\hat\gamma_{k+1}}{\hat\beta_{k+1}-\cfrac{\hat\alpha_{k+1}\hat\gamma_{k+2}}
{\hat\beta_{k+2}-\dots}} .
\end{equation}
Let us denote by $\mathcal C_{\rm R}(\omega,\lambda)$ and $\mathcal C_{\rm A}(\omega,\lambda)$ the
right-hand sides of Eq.~\eqref{eq:CF} built from the radial and angular coefficients,
normalized by $\hat\beta_0$. The quasinormal modes are the solutions of
\begin{equation}\label{eq:QNMcond}
\mathcal C_{\rm R}(\omega,\lambda)=0,\qquad \mathcal C_{\rm A}(\omega,\lambda)=0,
\end{equation}
which we solve with a two-dimensional Newton method in $(\omega,\lambda)$, truncating the
fractions at $n_{\max}=60$ for the fundamental mode and the first two overtones, and at $n_{\max}=500$ for the higher overtones, whose convergence is much slower.

\begin{figure*}
    \centering
    \includegraphics[width=0.45\linewidth]{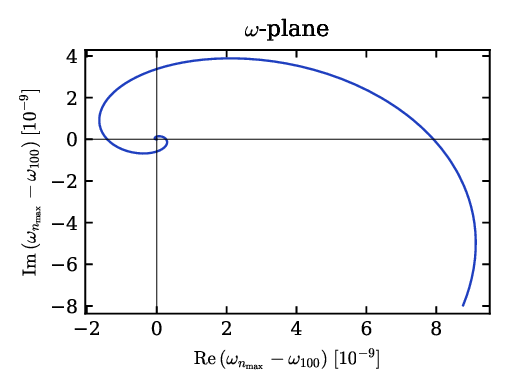}
    \includegraphics[width=0.45\linewidth]{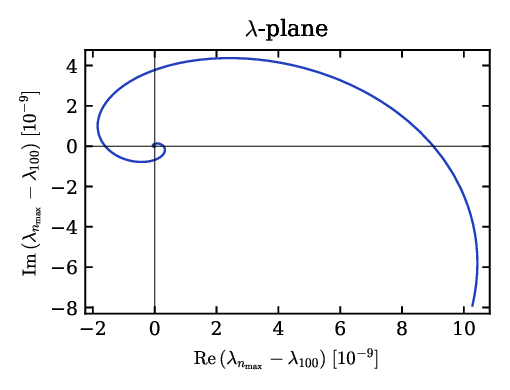}
    \caption{Convergence of the quasinormal mode frequency $\omega$ (left panel)
and the angular separation constant $\lambda$ (right panel) for the first
overtone ($n=1$) of the gravitational-led mode ($b=+1$, $\vs=1$)  of a
Kerr--Newman black hole with $M=1$, $Q=0.4$, $a=0.2$, and
$\ell=m=2$. The truncation order $n_{\max}$ of both radial and angular continued
fractions is increased from $n_{\max}=30$ to $n_{\max}=100$ in unit steps.
Each panel shows the difference with respect to the reference value obtained at $n_{\max}=100$, i.e. $\omega_{n_{\max}}-\omega_{100}$ (left) and $\lambda_{n_{\max}}-\lambda_{100}$ (right), in units of $10^{-9}$. The spiral-like trajectories illustrate the rapid
convergence of Leaver's method.}
    \label{fig1}
\end{figure*}

The starting point is taken from the Kerr--Newman QNM
literature or from the small-$a\omega$ expansion of $\lambda$, Eq.~\eqref{eq:series}.

Table~\ref{tab:leaver} shows the fundamental mode and the first five overtones of the $\ell=m=2$ gravitational-led mode, and Table~\ref{tab:multipoles} the fundamental mode for $\ell=2,\dots,10$, with $M=1$, $Q=0.4$, $a=0.2$. 

Note that the values reported in the first row agree to nine significant figures with those reported in the first row of Table V in Ref.~\cite{Destounis:2026ljd}; with more digits, our fundamental mode reads $M\omega=0.4099182678-0.0886132632\,i$, $\lambda=4.16714822+0.01788057\,i$. 

Figure~\ref{fig1} shows the convergence of $\omega$ and $\lambda$ for the first overtone ($n=1$) as the truncation order is increased.

The results do not depend on $\vs$: the same $(\omega,\lambda)$ is obtained with $\vs=+1$ and $\vs=-1$, and
also when the radial and the angular fractions are evaluated with opposite values of $\vs$.
This is a numerical check of isospectrality, Eq.~\eqref{eq:isospec}. Table~\ref{tab:multipolesEM} lists the fundamental modes of the electromagnetic-led branch ($b=-1$) for $\ell=2,\dots,10$, in agreement with Table~V of Ref.~\cite{Destounis:2026ljd}.

\begin{table}[htbp]
\centering
\caption{\label{tab:leaver}QNM frequencies and corresponding angular
eigenvalues for the gravitational-led branch ($b=+1$)
with $M=1$, $Q=0.4$, $a=0.2$, $\ell=m=2$, and $\vs=1$,
for overtone numbers $n=0,\ldots,5$, with the Leaver continued fractions truncated at $n_{\max}=60$ for $n\le2$ and at $n_{\max}=500$ for $n\ge3$.}
\label{tab:overtones}
\begin{tabular}{|c|c|c|}
\toprule
\hline
$n$ & $M\omega$ & $\lambda$ \\
\midrule
\hline
0 & $0.409918-0.0886133\,i$ & $4.16715+0.0178806\,i$ \\\hline
1 & $0.387301-0.271244\,i$  & $4.17166+0.0547413\,i$ \\\hline
2 & $0.348424-0.468346\,i$  & $4.17940+0.0945461\,i$ \\\hline
3 & $0.304008-0.682140\,i$  & $4.18817+0.137748\,i$  \\\hline
4 & $0.261863-0.906833\,i$  & $4.19640+0.183174\,i$  \\\hline
5 & $0.224416-1.13443\,i$  & $4.20360+0.229201\,i$  \\\hline
\bottomrule
\end{tabular}
\end{table}

\begin{table}[htbp]
\centering
\caption{Fundamental QNM frequencies ($n=0$) and
corresponding angular eigenvalues for the gravitational-led
branch ($b=+1$) with $M=1$, $Q=0.4$, $a=0.2$, $m=2$,
and $\vs=1$, for different values of the multipole
number $\ell$.}
\label{tab:multipoles}
\begin{tabular}{|c|c|c|}
\toprule
\hline
$\ell$ & $M\omega$ & $\lambda$ \\\hline
\midrule
2  & $0.409918-0.0886133\,i$ & $4.16715+0.0178806\,i$ \\\hline
3  & $0.640392-0.0923383\,i$ & $4.81352+0.0129736\,i$ \\\hline
4  & $0.854850-0.0939523\,i$ & $5.56637+0.0101653\,i$ \\\hline
5  & $1.062740-0.0947581\,i$ & $6.38747+0.0082996\,i$ \\\hline
6  & $1.267371-0.0952215\,i$ & $7.25372+0.00695777\,i$ \\\hline
7  & $1.470168-0.0955160\,i$ & $8.15080+0.00594421\,i$ \\\hline
8  & $1.671837-0.0957172\,i$ & $9.06960+0.00515194\,i$ \\\hline
9  & $1.872765-0.0958621\,i$ & $10.0042+0.00451634\,i$ \\\hline
10 & $2.073183-0.0959709\,i$ & $10.9504+0.00399569\,i$ \\\hline
\bottomrule
\end{tabular}
\end{table}

\begin{table*}[htbp]
\centering
\caption{\label{tabella3}Fundamental QNM frequencies ($n=0$) and corresponding
angular eigenvalues for the electromagnetic-led branch ($b=-1$)
with $M=1$, $Q=0.4$, $a=0.2$, $m=2$, and $\vs=+1$,
for different values of the multipole number $\ell$. Leaver's continued fractions are truncated at $n_{\max}=60$.}
\label{tab:multipolesEM}
\begin{tabular}{|c|c|c|}
\toprule\hline
$\ell$ & $M\omega$ & $\lambda$ \\\hline
\midrule
2  & $0.515048591-0.095571407\,i$ 
   & $-4.179676202-0.012800451\,i$ \\\hline
3  & $0.722988266-0.096343419\,i$ 
   & $-4.825125883-0.010345259\,i$ \\\hline
4  & $0.927184946-0.096622983\,i$ 
   & $-5.575944112-0.008608141\,i$ \\\hline
5  & $1.129585616-0.096746488\,i$ 
   & $-6.395420742-0.007286312\,i$ \\\hline
6  & $1.330947246-0.096806163\,i$ 
   & $-7.260448499-0.006253183\,i$ \\\hline
7  & $1.531642518-0.096835772\,i$ 
   & $-8.156592926-0.005430054\,i$ \\\hline
8  & $1.731881467-0.096849928\,i$ 
   & $-9.074662661-0.004762861\,i$ \\\hline
9  & $1.931793125-0.096855683\,i$ 
   & $-10.008638353-0.004213474\,i$ \\\hline
10 & $2.131461675-0.096856709\,i$ 
   & $-10.954459552-0.003754590\,i$ \\\hline
\bottomrule
\end{tabular}
\end{table*}

\section{Post-Newtonian solution}\label{sec:PN}

\subsection{Leading order}
We insert Eq.~\eqref{eq:series} for $\lambda$ with $\lambda_0=bR_\ell$, apply
Eq.~\eqref{eq:rulePN} at fixed $r$, and multiply by
$\Delta\,\mathcal D\,\mu_Q^2/\eta^{6}$. At $O(\eta^0)$ we obtain an Euler equation,
\begin{equation}
r^2W''+(1-3\vs)rW'-\Lambda_\ell W=0,\label{eq:euler}
\end{equation}
since $\kappa^2-\lambda_0^2=-\Lambda_\ell$. Its solutions are $r^{\beta_\pm}$ with
\begin{equation}
\beta_\pm=\tfrac{3\vs}{2}\pm\big(\ell+\tfrac12\big).
\end{equation}
At this order the branch $b$ drops out. Denoting by $L_0$ the operator on the left-hand side of Eq.~\eqref{eq:euler}, on a power of $r$ one has
\begin{equation}\label{eq:L0}
L_0\big[r^{\beta_++j}\big]\propto j\,(j+2\ell+1)\,r^{\beta_++j}.
\end{equation}

\subsection{Ansatz and resonance condition}
Let us write
\begin{equation}\label{eq:ansatz}
W_{\rm in}=r^{\alpha}\sum_{k\ge0}\eta^ku_k(r),\qquad
\alpha=\beta_++\sum_{k\ge1}\nu_k^{\rm in}\eta^k,
\end{equation}
with $u_0=1$ and $u_k$ Laurent polynomials in $r$, containing powers of $\omega r$, $M/r$,
$a/r$ and $Q^2/r^2$. We normalize by requiring that $u_{k>0}$ has no $r^0$ term. At order
$\eta^k$,
\begin{equation}
L_0[r^{\beta_+}u_k]+(2\ell+1)\nu_k^{\rm in}\,r^{\beta_+}=-\sum_j s_{kj}\,r^{\beta_++j},
\end{equation}
where the right-hand side is the known source. Eq.~\eqref{eq:L0} fixes the coefficient of
$r^j$ for every $j\ne0$. The $j=0$ component is resonant: it would produce
$r^{\beta_+}\log r$. Instead it fixes the exponent,
\begin{equation}
\nu_k^{\rm in}=-\frac{s_{k0}}{(2\ell+1)}\quad(\text{in the normalization of }L_0).
\end{equation}
This is the usual procedure of resumming the secular $\log r$ terms of the PN solution,
$r^{\beta_+}(1+c\log r+\tfrac12c^2\log^2r+\dots)=r^{\beta_++c}$, done order
by order. The $u_k$ then stay purely polynomial, and the exponentiation is automatic: in
the fixed-exponent form the $\eta^6\log^2r$ coefficient is exactly
$\tfrac12(\nu^{\rm in}_3)^2$. The other resonance, $j=-(2\ell+1)$, is not an integer for
generic $\ell$; for integer $\ell\ge2$ it first appears at $O(\eta^{2(2\ell+1)})$, beyond
$\eta^9$. For $\ell=1$, allowed for $b=-1$, it appears already at $O(\eta^6)$; the EM dipole is therefore excluded from the generic-$\ell$ results of this section.

\subsection{Extracting $\nu$}
The exponent $\alpha$ also contains pieces that come from the prefactors in the definition
of $W$ and shift both solutions equally. Repeating the construction from $\beta_-$ (the
second branch, at non-integer $\ell$) gives
\begin{equation}
\alpha_\pm=\tfrac{3\vs}{2}+\tau(\eta)\pm\big(\nu+\tfrac12\big).
\end{equation}
The half-difference $\nu=\tfrac12(\alpha_+-\alpha_-)-\tfrac12$ is insensitive to common prefactors $r^{\tau}$ of both solutions, and the exchange $\alpha_+\leftrightarrow\alpha_-$ corresponds to the MST symmetry $\nu\to-\nu-1$. It is the MST renormalized angular momentum, i.e.,  the
monodromy (Floquet) exponent around both horizons. We find
$\tau=2iM\omega\,\eta^3$ exactly.

This value follows from the Wronskian,
$r^{\alpha_++\alpha_--1}\propto e^{-\int\mathcal F}$. The $1/r$ coefficient of $\mathcal F$
at $r\gg M$ receives $(1-3\vs)$ from the first term and $-4iM\omega$ from
$-2i\omega(r^2+a^2)/\Delta=-2i\omega (dr_*/dr)$ with $r_*$ the tortoise coordinate. The shift is therefore the factor $r^{2iM\omega}$ generated by the logarithm in the tortoise coordinate, $dr_*/dr=(r^2+a^2)/\Delta$. Hence
\begin{equation}\label{eq:nudef}
\nu=\alpha_+-\tfrac12-\tfrac{3\vs}{2}-2iM\omega\,\eta^3 .
\end{equation}
We write $\nu=\ell+\sum_k\nu_k\eta^k$, so that $\nu_k=\nu_k^{\rm in}$ for $k\neq3$ and $\nu_3=\nu_3^{\rm in}-2iM\omega$.

\subsection{Results}
We carried out the recursion with exact rational arithmetic through $\eta^9$, for symbolic
$\ell,m,\vs,b$ and symbolic $\lambda_{1,2,3}$. $M$ is eliminated via $M=2\kappa Q/3$ and
reductions use $b^2=\vs^2=1$, $R_\ell^2=\kappa^2+\Lambda_\ell$. The full $u_k$ are provided
in the ancillary file. The first two orders are
\beq
u_1=i\,c_1\,\omega r,
\eeq
with
\bea
c_1&=&\frac{\gamma_1(2\ell+1)-3\vs}{2(\ell+1)}\nonumber\\
&+&\frac{(\gamma_1-1)(2\ell+1+3\vs)\,\kappa}{6(\ell+1)(\lambda_0+\vs\kappa)},
\eea
and
\begin{equation}
u_2=\frac{i\,am\,(2\ell+1+3\vs)}{2\ell\,r}+\big(\cdots\big)\frac{M}{r}+\big(\cdots\big)(\omega r)^2 .
\end{equation}
The complete expression of $u_2$ is given in the ancillary file.
The denominator $\lambda_0+\vs\kappa\propto3\vs M+2Q\lambda_0$ is the apparent-singularity
factor; it appears squared in $u_2$.

All coefficients not of order $\eta^{3k}$ vanish identically,
$\nu_1=\nu_2=\nu_4=\nu_5=\nu_7=\nu_8=0$, since $M\omega$, $Q\omega$ and $a\omega$ are all $O(\eta^3)$.

The third order implies a consistency with the angular problem, namely
\begin{equation}
\nu^{\rm in}_3=2iM\omega+\frac{2\lambda_0\,a\omega}{2\ell+1}\Big(\lambda_1-\lambda_1^{\rm ang}\Big),
\end{equation}
where $\lambda_1^{\rm ang}$ is given by the first of Eqs.~\eqref{eq:l3}. With Eq.~\eqref{eq:nudef},
$\nu_3=0$ if and only if $\lambda_1$ equals the angular coefficient. Requiring, as in the Kerr case~\cite{Sasaki:2003xr}, that the renormalized angular momentum contain no term linear in the frequency, $\nu-\ell=O(\omega^2)$, the radial resonance condition reproduces the angular first-order coefficient. This provides a nontrivial consistency check between the radial and angular equations. 

At sixth order, with $\lambda_0=bR_\ell$, we find
\begin{widetext}
\begin{align}
\nu_6&=\frac{2Q^2\omega^2\,N_Q}{9(2\ell-1)\ell(\ell+1)(2\ell+1)(2\ell+3)}
+a^2\omega^2\Bigg[\frac{2N_0}{(2\ell-1)\ell(\ell+1)(2\ell+1)(2\ell+3)(4\kappa^2-9)^2}\nonumber\\
&\qquad+\frac{4m\lambda_1N_1}{\ell^2(\ell+1)^2(2\ell+1)^3(4\kappa^2-9)}\nonumber\\
&\qquad+\frac{2m^2N_2}{(2\ell-1)\ell^3(\ell+1)^3(2\ell+1)^3(2\ell+3)(4\kappa^2-9)^2}
+\frac{\lambda_1^2+2\lambda_0\lambda_2}{2\ell+1}-\frac{4\lambda_0^2\lambda_1^2}{(2\ell+1)^3}\Bigg],
\label{eq:nu6}
\end{align}
with
\begin{align*}
N_Q&=(27-60\kappa^{2})\ell^{4} +(54-120\kappa^{2})\ell^{3} +(36-76\kappa^{2}-36\kappa\lambda_0)\ell^{2}
+(9-16\kappa^{2}-36\kappa\lambda_0)\ell +54-42\kappa^{2}-54\kappa\lambda_0,\\
N_0&=-(16\kappa^{4}+216\kappa^{2}+81)\ell^{4} -2(16\kappa^{4}+216\kappa^{2}+81)\ell^{3}
-(80\kappa^{4}+48\kappa^{3}\lambda_0-216\kappa^{2}+108\kappa\lambda_0+405)\ell^{2}\\
&\quad-(64\kappa^{4}+48\kappa^{3}\lambda_0-432\kappa^{2}+108\kappa\lambda_0+324)\ell
+408\kappa^{4}+360\kappa^{3}\lambda_0-1296\kappa^{2}-648\kappa\lambda_0+972,\\
N_1&=-(8\kappa^{2}\lambda_0+24\kappa+18\lambda_0)(\ell^{4}+2\ell^3)
-(36\kappa^{3}+68\kappa^{2}\lambda_0-45\kappa-90\lambda_0)\ell^{2}\\
&\quad-(36\kappa^{3}+60\kappa^{2}\lambda_0-69\kappa-108\lambda_0)\ell
-6\kappa^{3}-10\kappa^{2}\lambda_0+12\kappa+18\lambda_0,\\
N_2&=-(192\kappa^{4}+288\kappa^{2}+972)(\ell^{8}+4\ell^7)\\
&\quad-(2032\kappa^{4}+576\kappa^{3}\lambda_0+6408\kappa^{2}+1296\kappa\lambda_0-7209)\ell^{6}\\
&\quad-(3408\kappa^{4}+1728\kappa^{3}\lambda_0+15192\kappa^{2}+3888\kappa\lambda_0-35235)\ell^{5}\\
&\quad-(9632\kappa^{4}+8112\kappa^{3}\lambda_0-11736\kappa^{2}-10908\kappa\lambda_0-15390)\ell^{4}\\
&\quad-(14480\kappa^{4}+13344\kappa^{3}\lambda_0-47448\kappa^{2}-28296\kappa\lambda_0+32481)\ell^{3}\\
&\quad-(5880\kappa^{4}+5640\kappa^{3}\lambda_0-24120\kappa^{2}-14040\kappa\lambda_0+22113)\ell^{2}\\
&\quad+(920\kappa^{4}+744\kappa^{3}\lambda_0-1944\kappa^{2}-756\kappa\lambda_0+648)\ell\\
&\quad+408\kappa^{4}+360\kappa^{3}\lambda_0-1296\kappa^{2}-648\kappa\lambda_0+972 .
\end{align*}
\end{widetext}
Eq.~\eqref{eq:nu6} has been checked against the full recursion at random real values of all
parameters to a relative accuracy of $10^{-14}$. $\nu_6$ is even in $a\omega$ and independent of $\vs$.  Moreover, once $\lambda_1$ and $\lambda_2$ are given by the angular perturbation theory, Eq.~\eqref{eq:l3}, the $a^2\omega^2$ bracket in Eq.~\eqref{eq:nu6} vanishes identically, although its individual terms are $O(1)$ (we verified this to $10^{-30}$ for $\ell=2,\dots,6$, both $b$ and several $m$). Hence $\nu_6=2Q^2\omega^2N_Q/[9(2\ell-1)\ell(\ell+1)(2\ell+1)(2\ell+3)]$ is independent of $a$, in analogy with the Kerr case, where $\nu$ has no $a^2\omega^2$ term at this order. This provides a nontrivial check of $\lambda_2$ and explains the absence of $a^2\omega^2$ terms in Eq.~\eqref{eq:nufixed} and Table~\ref{tab:nu}.
For example,
\begin{widetext}
\bea
\nu_{\ell=2}&=&2-
\frac{383M^2-80Q^2+15bM\sqrt{9M^2+16Q^2}}{210}
\,\omega^2\eta^6\nonumber\\
&+&\frac{am\omega^3\eta^9}{21}
\left(
11M^2+\frac{bM(9M^2+20Q^2)}{\sqrt{9M^2+16Q^2}}
\right)
+\mathcal{O}(\eta^{10})\,,\nonumber\\
\nu_{\ell=3}&=&3-
\frac{493M^2-100Q^2+9bM\sqrt{9M^2+40Q^2}}{420}
\,\omega^2\eta^6\nonumber\\
&+&\frac{am\omega^3\eta^9}{630}
\left(
89M^2-5Q^2+
\frac{3bM(9M^2+55Q^2)}{\sqrt{9M^2+40Q^2}}
\right)\nonumber\\
&+& \mathcal{O}(\eta^{10})\,,\nonumber\\
\nu_{\ell=4}&=&4-
\frac{12181M^2-2452Q^2+387bM\sqrt{M^2+8Q^2}}{13860}
\,\omega^2\eta^6\nonumber\\
&+&\frac{am\omega^3\eta^9}{34650}
\left(
2113M^2-161Q^2+
\frac{bM(113M^2+1291Q^2)}{\sqrt{M^2+8Q^2}}
\right)\nonumber\\
&+& \mathcal{O}(\eta^{10})\,.\label{eq:nufixed}
\eea

\end{widetext}

Let us consider now the structure of the $\lambda$-dependence.
The terms of $\nu$ that depend on $\lambda_{1,2,3}$ alone, with no further factor of $M$ or
$Q$, are exactly the expansion of the static exponent
\bea\label{eq:static}
\nu_{\rm st}&=&-\tfrac12+\sqrt{\big(\ell+\tfrac12\big)^2+\lambda^2-\lambda_0^2}\nonumber\\
&\equiv&\nu_{\rm st}^{(0)}+\nu_{\rm st}^{(1)}a\omega+\nu_{\rm st}^{(2)}a^2\omega^2\nonumber\\
&+&\nu_{\rm st}^{(3)}a^3\omega^3+O(a^4\omega^4)\,,
\eea
since $\lambda^2-\kappa^2$ plays the role of $\Lambda_\ell$ in the Euler equation. At
$O((a\omega)^2)$ this gives 
\beq
\nu_{\rm st}^{(2)}=\frac{(\lambda_1^2+2\lambda_0\lambda_2)}{(2\ell+1)}-\frac{4\lambda_0^2\lambda_1^2}{(2\ell+1)^3}
\eeq
in Eq.~\eqref{eq:nu6}. At $O((a\omega)^3)$ it gives
\begin{equation}
\nu_{\rm st}^{(3)}=\frac{2(\lambda_1\lambda_2+\lambda_0\lambda_3)}{2\ell+1}
-\frac{4\lambda_0\lambda_1(\lambda_1^2+2\lambda_0\lambda_2)}{(2\ell+1)^3}
+\frac{16\lambda_0^3\lambda_1^3}{(2\ell+1)^5},
\end{equation}
which we verified in $\nu_9$.

At the ninth order one finds that 
$\nu_9$ is odd in $a$, contains $\lambda_{1,2,3}$, and is independent of $\vs$. It has
1238 terms before simplification; it is given in the ancillary file.

\begin{table}
\caption{$\nu_6$ and $\nu_9$ (coefficients of $\eta^6$, $\eta^9$) for $M=1$, $a=\omega=0.1$,
with $\lambda_{1,2,3}$ from Eqs.~\eqref{eq:l3}. Identical for $\vs=\pm1$;
$\nu_3=0$ in all cases. 
}
\label{tab:nu}
\begin{tabular}{|c|c|c|c|r|r|}
\toprule\hline
$Q$ & $m$ & $\ell$ & $b$ & $\nu_6$ & $\nu_9$\\
\midrule\hline
0.3 & 2 & 2 & $+1$ & $-0.02020317$ & $1.3660\,\times 10^{-4}$\\\hline
0.3 & 2 & 2 & $-1$ & $-0.01558731$ & $7.2928\,\times 10^{-5}$\\\hline
0.6 & 1 & 2 & $+1$ & $-0.01961086$ & $7.2460\,\times 10^{-5}$\\\hline
0.6 & $-1$ & 3 & $-1$ & $-0.00984438$ & $-1.1006\,\times 10^{-5}$\\\hline
0.4 & 3 & 4 & $+1$ & $-0.00892716$ & $1.9904\,\times 10^{-5}$\\\hline
\bottomrule
\end{tabular}
\end{table}

\subsection{Checks}
We have performed the following checks:

\begin{enumerate}
\item \emph{Residual.} Substituting $W_{\rm in}$ into Eq.~\eqref{eq:radial} with
Eq.~\eqref{eq:rulePN}, the residual scales as $\eta^{10}$. This holds for integer and
non-integer $\ell$, both $b$ and both $\vs$, numerically and with exact rationals in
\textit{Mathematica}.
\item \emph{Isospectrality.} $\nu$ is independent of $\vs$ (Table~\ref{tab:nu}).
\item \emph{Angular consistency.} $\nu_3=0\Leftrightarrow\lambda_1=\lambda_1^{\rm ang}$.
\item \emph{Schwarzschild limit.} For $a=0$ and $Q\to0$ ($Q^2\kappa^2\to9M^2/4$,
$Q^2\kappa\lambda_0\to9bM^2/4$), Eq.~\eqref{eq:nu6} becomes
\begin{align}
\nu_6&\to-\frac{M^2\omega^2}{2}\,\frac{60\ell^4+120\ell^3+76\ell^2+16\ell+42}
{(2\ell-1)\ell(\ell+1)(2\ell+1)(2\ell+3)}\nonumber\\
&\quad-\frac{M^2\omega^2}{2}\,\frac{b\,(36\ell^2+36\ell+54)}{(2\ell-1)\ell(\ell+1)(2\ell+1)(2\ell+3)}.
\end{align}
This equals the MST result
\begin{align}
\nu-\ell&=\frac{\epsilon^2}{2\ell+1}\Big[-2-\frac{s^2}{\ell(\ell+1)}\nonumber\\
&\quad+\frac{((\ell+1)^2-s^2)^2}{(2\ell+1)(2\ell+2)(2\ell+3)}\nonumber\\
&\quad-\frac{(\ell^2-s^2)^2}{(2\ell-1)2\ell(2\ell+1)}\Big]+O(\epsilon^4)\quad(a=0),
\end{align}
with $\epsilon=2M\omega$, for $s=2$ ($b=+1$) and $s=1$ ($b=-1$). For instance
$\ell=2,b=+1$ gives $-2.038095\,M^2\omega^2$.
\end{enumerate}

\section{Near-extremal modes}\label{sec:NE}

In this section we derive the zero-damped quasinormal modes of near-extremal Kerr--Newman, whose frequency
approaches the superradiant bound $m\Omega_H$, by matched asymptotic expansions of the
normal-form radial equation~\eqref{eq:QRpf}.

\subsection{Setup}
Let
\begin{equation}
\delta\equiv r_+-r_-,\quad \mathcal R\equiv r_+^2+a^2,\quad
\Omega_H=\frac{a}{\mathcal R},\quad T_H=\frac{\delta}{4\pi\mathcal R},
\end{equation}
and trade $(M,Q)$ for the horizon radii, $M=(r_++r_-)/2$, $Q^2=r_+r_--a^2$. The limit
$\delta\to0$ is taken at fixed $a$ and $r_+$, i.e.\ along the family
$r_-=r_+-\delta$. Then $\mu_Q=M^2-Q^2=a^2+\delta^2/4$ stays finite (for $a\neq0$), and so do $\gamma_1$
and $\gamma_2$; note, however, that $\gamma_{1,2}=O(M^2/a^2)$, so that for small $a$ the perturbative expansion~\eqref{eq:l3} is not applicable here (e.g., $\gamma_1\simeq49$ for $a=0.2$). At extremality $M=r_+$, $Q^2=r_+^2-a^2$ and
\begin{equation}
\kappa^2-\tfrac94\;\to\;\frac{9a^2}{4(r_+^2-a^2)} .
\end{equation}
The near-horizon region is resolved by the stretched coordinate
\begin{equation}
\zeta=\frac{r-r_+}{\delta}\in[0,\infty),
\end{equation}
which maps $r_+$ to $\zeta=0$ and $r_-$ to $\zeta=-1$. 

\subsection{Near-horizon region}
Write $\omega=\omega_R+\delta f$ and expand $\delta^2\mathcal Q_R$ at fixed $\zeta$. The term of order
$\delta^{-2}$ is proportional to $(\mathcal R\,\omega_R-am)^2$; it is absent, and the limit is
finite, if and only if
\begin{equation}
\omega_R=\frac{am}{\mathcal R}=m\Omega_H ,
\end{equation}
the superradiant bound. With this choice the parameters $\varpi_\pm$ entering
Eq.~\eqref{eq:QRpf} stay finite,
\begin{equation}\label{eq:varpiNH}
\varpi_+=\mathcal R f,\qquad \varpi_-=\varpi_+-2\varpi_0,\qquad
\varpi_0\equiv\frac{mar_+}{\mathcal R},
\end{equation}
where $\varpi_-$ follows from $r_-^2=r_+^2-2r_+\delta+O(\delta^2)$. The apparent singularity
$r_s$ stays at finite distance from $r_+$, so it lies in the far region.

At $\delta\to0$ with $\zeta$ fixed, $\delta^2\mathcal Q_R$ tends to a potential with three regular singular
points, $\zeta=0,-1,\infty$:
\begin{equation}\label{eq:QNH}
\psi_{\zeta\zeta}+\Big[\frac{A_+}{\zeta^2}+\frac{A_-}{(1+\zeta)^2}
+\frac{h(1-h)-A_+-A_-}{\zeta(1+\zeta)}\Big]\psi=0,
\end{equation}
with $A_\pm=\tfrac14\big[1-\big(\tfrac{1+3\vs}{2}\pm2i\varpi_\pm\big)^2\big]$ the
double-pole coefficients of Eq.~\eqref{eq:QRpf}, evaluated with
Eq.~\eqref{eq:varpiNH}. The only new datum is the coefficient of $\zeta^{-2}$ at large $\zeta$,
\begin{align}\label{eq:A2}
h(1-h)&=\frac{4a^4m^2}{\mathcal R^2}-\frac{8a^2+r_+^2}{4(a^2-r_+^2)}-\lambda^2\nonumber\\
&=\tfrac14+4c_H^2+\big(\kappa^2-\tfrac94\big)-\lambda^2 ,
\end{align}
where we used $\vs^2=1$ and
\begin{equation}
c_H\equiv a\,m\Omega_H=\frac{a^2m}{\mathcal R}
\end{equation}
is the value of $a\omega$ at the superradiant frequency. The large-$\zeta$ behaviour
$\psi\sim \zeta^{h},\zeta^{1-h}$ defines
\begin{equation}\label{eq:h}
h=\tfrac12+\sqrt{\lambda^2-\big(\kappa^2-\tfrac94\big)-4c_H^2}\,,
\end{equation}
with $\lambda$ the angular eigenvalue evaluated at the real value $a\omega=c_H$. Equivalently,
$h=\tfrac12+\sqrt{S_\lambda}/\big(2\mathcal R\sqrt{r_+^2-a^2}\big)$ with
\begin{align}
S_\lambda&=4r_+^6\lambda^2+a^2r_+^4(4\lambda^2-9)\nonumber\\
&\quad-2a^4r_+^2(9+8m^2+2\lambda^2)+a^6(16m^2-9-4\lambda^2).
\end{align}

\subsection{Ingoing solution}
The local exponents of Eq.~\eqref{eq:QNH} are those of the full radial equation:
$\psi\sim  \zeta^{f_+/2}$ or $\zeta^{1-f_+/2}$ at $\zeta=0$, and $(1+\zeta)^{f_-/2}$ or $(1+\zeta)^{1-f_-/2}$ at
$\zeta=-1$, with
\begin{equation}
f_\pm=\frac{1-3\vs}{2}\mp2i\varpi_\pm .
\end{equation}
As in Sec.~\ref{sec:radial}, the solution ingoing at the future horizon ($W$ regular at $r_+$)
is $\psi\sim  \zeta^{f_+/2}=\zeta^{(1-\rho_+)/2}$, the same branch selected by the Leaver
ansatz~\eqref{eq:ansR}. Hence
\begin{equation}\label{eq:psiinNH}
\psi_{\rm in}=\zeta^{f_+/2}(1+\zeta)^{f_-/2}\;{}_2F_1\big(\mathfrak a,\mathfrak b;\mathfrak c;-\zeta\big),
\end{equation}
with
\begin{align}
\mathfrak c&=f_+=\frac{1-3\vs}{2}-2i\varpi_+,\nonumber\\
\mathfrak a&=\frac{f_++f_-}{2}-h=\frac{1-3\vs}{2}-2i\varpi_0-h,\nonumber\\
\mathfrak b&=\frac{f_++f_-}{2}+h-1=h-\frac{1+3\vs}{2}-2i\varpi_0 .
\end{align}
Only $\mathfrak c$ depends on the frequency shift $f$; $\mathfrak a$ and $\mathfrak b$ depend
on $m$, $a$, $r_+$ and $\lambda$ only. For $\zeta\to\infty$,
\begin{align}\label{eq:conn}
\psi_{\rm in}&\simeq\mathcal A_h\,\zeta^{h}+\mathcal A_{1-h}\,\zeta^{1-h},\nonumber\\
\mathcal A_h&=\frac{\Gamma(\mathfrak c)\,\Gamma(2h-1)}{\Gamma(\mathfrak b)\,\Gamma(\mathfrak c-\mathfrak a)},\qquad
\mathcal A_{1-h}=\frac{\Gamma(\mathfrak c)\,\Gamma(1-2h)}{\Gamma(\mathfrak a)\,\Gamma(\mathfrak c-\mathfrak b)},
\end{align}
where
\bea
\mathfrak c-\mathfrak a&=&h+\frac{f_+-f_-}{2}=h-i(\varpi_++\varpi_-)\nonumber\\
&=& h-2i(\varpi_+-\varpi_0).
\eea

\subsection{Matching and quantization}
In the far region, $y=r-r_+=\delta \zeta$ fixed with $y\ll r_+$, the solution is that of the exact
extremal equation at $\omega=m\Omega_H$. For $y\to0$ it behaves as
$\psi_{\rm far}\propto y^h+K_{\rm far}\,y^{1-h}$, where $K_{\rm far}=O(1)$ is fixed by the
outgoing condition at infinity. In terms of $y$ the near solution reads
$\mathcal A_h\delta^{-h}y^h+\mathcal A_{1-h}\delta^{h-1}y^{1-h}$, and matching in the overlap
region $\delta\ll y\ll r_+$ gives
\begin{equation}\label{eq:match}
\frac{\mathcal A_h}{\mathcal A_{1-h}}
=\frac{\Gamma(2h-1)\,\Gamma(\mathfrak a)\,\Gamma(\mathfrak c-\mathfrak b)}
{\Gamma(1-2h)\,\Gamma(\mathfrak b)\,\Gamma(\mathfrak c-\mathfrak a)}
=\frac{\delta^{2h-1}}{K_{\rm far}} .
\end{equation}
For $\operatorname{Re}h>\tfrac12$ the right-hand side vanishes as $\delta\to0$: at leading
order the growing branch $\zeta^h$ must be absent from the near solution, $\mathcal A_h=0$. This
requires a pole of $\Gamma(\mathfrak b)$ or of $\Gamma(\mathfrak c-\mathfrak a)$.
$\mathfrak b$ does not depend on $f$, and for $\vs=-1$ (allowed by isospectrality) it reads
$\mathfrak b=h+1-2i\varpi_0$, which is never a non-positive integer. Hence
\begin{equation}
\mathfrak c-\mathfrak a=-n,\qquad n=0,1,2,\dots,
\end{equation}
independently of $K_{\rm far}$. With Eq.~\eqref{eq:varpiNH},
\begin{equation}
\varpi_+=\varpi_0-\frac i2\,(n+h),\qquad
f_n=\frac{mar_+}{\mathcal R^2}-\frac{i(n+h)}{2\mathcal R},
\end{equation}
and, since $\delta/\mathcal R=4\pi T_H$,
\begin{equation}\label{eq:ZDM}
\omega_n=m\Omega_H+2\pi T_H\Big[\frac{2mar_+}{\mathcal R}-i(n+h)\Big]+O\big(\delta^{2}\big)\,.
\end{equation}
The imaginary part is negative, as for the Leaver modes of Table~\ref{tab:leaver}: the
modes decay, with damping time $\propto T_H^{-1}$, and become long-lived in the extremal
limit. The remainder in Eq.~\eqref{eq:ZDM} is $O(\delta^2)$ for ${\rm Re}\,h\ge1$, which is the case for all modes considered here (see Tables~\ref{tab:NE02} and~\ref{tab:NE04}); for $\tfrac12<{\rm Re}\,h<1$ the correction~\eqref{eq:corrNE} below, of order $\delta^{2h}$, dominates. 

We have checked the Kerr limit: in the limit $Q\to0$, with $a=M(1-\epsilon_K)$ and $\epsilon_K\ll1$: $m\Omega_H\simeq\frac{m}{2M}
-\frac{m\sqrt{2\epsilon_K}}{2M}$ and $2\pi T_H\cdot m=\frac{m\sqrt{2\epsilon_K}}{2M}$, so
$\operatorname{Re}\omega_n=\frac{m}{2M}+O(\epsilon_K)$, as known for Kerr zero-damped
modes~\cite{Bianchi:2021mft,Hod:2008se,Yang:2012pj}. 

The leading correction to Eq.~\eqref{eq:ZDM} is obtained as follows. Writing $\mathfrak c-\mathfrak a=-n+\varepsilon_n$, using
$1/\Gamma(-n+\varepsilon_n)\simeq(-1)^nn!\,\varepsilon_n$ and
$\Gamma(1-2h-n)=(-1)^n\Gamma(1-2h)/(2h)_n$ [with $(x)_n=\Gamma(x+n)/\Gamma(x)$ the Pochhammer symbol] in Eq.~\eqref{eq:match},
\begin{equation}
\varepsilon_n=\frac{(2h)_n}{n!}\,\frac{\Gamma(\mathfrak b)}{\Gamma(2h-1)\,\Gamma(\mathfrak b+1-2h)}\,
\frac{\delta^{2h-1}}{K_{\rm far}},\label{eq:corrNE}
\end{equation}
and $\Delta\varpi_+=\tfrac i2\varepsilon_n$, i.e.\ $\Delta\omega_n=2\pi i\,T_H\,\varepsilon_n$. For
complex $h=\tfrac12+ih_I$, $\delta^{2h-1}$ is oscillatory and Eq.~\eqref{eq:match} must be
solved as a whole: this is the branching into damped modes. 

In Tables~\ref{tab:NE02} and \ref{tab:NE04} the analytical column is obtained by inserting in Eq.~\eqref{eq:h} the exact (numerical) angular eigenvalue at the real value $a\omega=c_H$, computed on the actual (non-extremal) background, with $\kappa^2-\tfrac94$ and $\mathcal R$ evaluated at the actual $r_+$; the difference with respect to the extremal background is formally of higher order. The perturbative expansion~\eqref{eq:l3} cannot be used here, because $\gamma_{1,2}=O(M^2/a^2)$ makes the effective expansion parameter $\gamma_{1,2}\,a\omega$ of order unity. The prediction therefore requires only the real-frequency angular eigenvalue, not the radial Leaver solution. The difference $M|\Delta\omega|$ decreases as $\delta^2$, as expected from Eq.~\eqref{eq:ZDM} for ${\rm Re}\,h>1$. 

\begin{table*}[htbp]
\centering
\caption{Comparison between the near-extremal analytical
prediction, Eq.~\eqref{eq:ZDM}, and the numerical QNM
frequencies obtained through Leaver's continued-fraction
method for $M=1$, $a=0.2$, $\ell=m=2$, $n=0$, and $b=+1$.
The charge is parametrized as
$Q=\sqrt{1-a^2-\delta^2/4}$, with
$\delta=r_+-r_-$; $h$ is given by Eq.~\eqref{eq:h}.}
\label{tab:NE02}
\begin{tabular}{|c|c|c|c|c|}
\toprule\hline
$\delta/2$ & $h$ & $M\omega_{\rm analytical}$
& $M\omega_{\rm Leaver}$ & $M|\Delta\omega|$ \\\hline
\midrule
0.020 & $3.72818$ & $0.38421466-0.06901471\,i$
      & $0.385747-0.073824\,i$ & $5.05\times10^{-3}$ \\\hline
0.010 & $3.78480$ & $0.38451271-0.03570229\,i$
      & $0.384898-0.036875\,i$ & $1.23\times10^{-3}$ \\\hline
0.005 & $3.81035$ & $0.38458940-0.01814409\,i$
      & $0.38468609-0.01843295\,i$ & $3.05\times10^{-4}$ \\\hline
0.002 & $3.82465$ & $0.38461120-0.00732689\,i$
      & $0.38462670-0.00737266\,i$ & $4.83\times10^{-5}$ \\\hline
\bottomrule
\end{tabular}
\end{table*}

\begin{table*}[htbp]
\centering
\caption{Same as Table~\ref{tab:NE02}, but for $a=0.4$.}
\label{tab:NE04}
\begin{tabular}{|c|c|c|c|c|}
\toprule\hline
$\delta/2$ & $h$ & $M\omega_{\rm analytical}$
& $M\omega_{\rm Leaver}$ & $M|\Delta\omega|$ \\\hline
\midrule
0.020 & $3.37106$ & $0.68909608-0.05616567\,i$
      & $0.691464-0.058961\,i$ & $3.66\times10^{-3}$ \\\hline
0.010 & $3.39285$ & $0.68951255-0.02875052\,i$
      & $0.690108-0.029446\,i$ & $9.15\times10^{-4}$ \\\hline
0.005 & $3.40370$ & $0.68961915-0.01454541\,i$
      & $0.68976841-0.01471897\,i$ & $2.29\times10^{-4}$ \\\hline
0.002 & $3.41017$ & $0.68964937-0.00585938\,i$
      & $0.68967329-0.00588711\,i$ & $3.66\times10^{-5}$ \\\hline
\bottomrule
\end{tabular}
\end{table*}

\section{Conclusions}

In this paper, exploiting the recent separation of the coupled gravitational and electromagnetic perturbation equations of the KN spacetime achieved by Hintz \cite{Hintz:2026jiw}, we have investigated several analytical and semi-analytical aspects of the resulting perturbation equations. We have computed the angular eigenvalue $\lambda$ up to third order in $a\omega$ by means of standard perturbation theory and established the exact isospectrality of the two spin sectors of the angular problem. We have shown that both the radial and angular equations exhibit the same singularity structure, characterized by an additional apparent singularity with respect to the standard CHE. This structure leads to four-term recurrence relations within Leaver's continued-fraction approach, which we have used to determine the QNM spectrum. Furthermore, by means of matched asymptotic expansions, we have derived an analytical expression for the zero-damped QNM frequencies in the near-extremal regime. Finally, we have constructed the PN expansion of the radial solution and determined the corresponding RAM, recovering the known MST results for both gravitational and electromagnetic perturbations in the Schwarzschild limit.

Concerning the computation of QNMs, in contrast to the numerical approach adopted in Ref.~\cite{Destounis:2026ljd}, the method used here is semi-analytical, combining high numerical accuracy with low computational cost. Its implementation is particularly straightforward and does not require dedicated computational resources, making systematic investigations of the QNM spectrum feasible on ordinary personal computers. A further advantage of Leaver's approach concerns the determination of higher overtones, whose numerical extraction is often considerably more challenging than that of the fundamental mode. Within the continued-fraction framework, higher overtones can be targeted by considering different inversions of the continued fraction, without modifying the underlying recurrence relations, although they require larger truncation orders, or Nollert's estimate of the remainder~\cite{Nollert:1993zz}. This makes the present approach particularly appealing for systematic investigations of the QNM spectrum across the KN parameter space, including the study of highly damped modes and the interplay between the gravitational-led and electromagnetic-led branches.

An even broader range of applications is opened up by the PN construction of the radial solution and the determination of the RAM. A natural next step consists in extending the present analysis to the inhomogeneous perturbation equations. To this end, a crucial ingredient is the decomposition of the point-particle source, and in particular of its stress-energy tensor, onto the basis of angular eigenfunctions associated with Hintz's separated equations. Once the corresponding source terms have been determined, the analytical machinery developed in this work can be exploited to construct the sourced perturbations within a systematic PN framework.

Together with the appropriate reconstruction and regularization procedures, these developments would pave the way towards a variety of calculations in the context of gravitational self-force theory, ranging from the analytical determination of GW fluxes at infinity and through the event horizon to the computation of conservative and dissipative corrections to the motion of a small body in the KN spacetime. The analytical knowledge of the RAM is particularly valuable in this context, as it provides a natural means of organizing and resumming logarithmic contributions arising in the PN expansion. Ultimately, the extension of these techniques to the sourced problem for coupled gravito-electromagnetic perturbations would allow one to address problems that have remained largely inaccessible to analytical investigations for several decades.

\section*{Acknowledgments}

D.B. and G.D.R. acknowledge membership of the Italian Gruppo Nazionale per
la Fisica Matematica (GNFM) of the Istituto Nazionale
di Alta Matematica (INdAM).

\bibliographystyle{apsrev}
\bibliography{ref}

\end{document}